\documentclass[preprint,12pt]{elsarticle}

\usepackage[T1]{fontenc}
\usepackage[utf8]{inputenc}
\usepackage{amsmath,amssymb,bm}
\usepackage{booktabs}
\usepackage{graphicx}
\usepackage{siunitx}
\usepackage[hypertexnames=false]{hyperref}
\usepackage{microtype}
\usepackage{float}

\begin{document}

\begin{frontmatter}

\title{Operational Variability as the Accuracy Limit of Phase-Referenced Roving Operational Deflection Shapes}

\author[fcq]{Carlos Domingo Mendez Gaona\corref{cor1}\fnref{orcid}}
\cortext[cor1]{Corresponding author.}
\fntext[orcid]{ORCID: \href{https://orcid.org/0000-0003-3232-9188}{0000-0003-3232-9188}.}
\ead{cmendez@qui.una.py}
\address[fcq]{Facultad de Ciencias Químicas, Universidad Nacional de Asunción,
Campus Universitario, San Lorenzo, Central, Paraguay}

\begin{abstract}
Roving operational-deflection-shape (ODS) measurements assume that sequential local
responses remain repeatable after phase referencing. This work quantifies the error budget
of that assumption on an industrial paperboard rewinder using 18 spatial points, 36
sequential directional records, 4096-Hz sampling, 80-s waveforms and a once-per-revolution
tachometer. Integer-sample trigger timing produces 301/302-sample pulse intervals; an
all-pulse linear regression yields residuals of 0.289 samples RMS, essentially the
$1/\sqrt{12}=0.289$-sample quantization floor, so within-record speed variation is
undetectable at the available trigger resolution. In contrast, the registered motor-1X
response is not perfectly repeatable. Across non-overlapping 1-s blocks, the
energy-weighted amplitude coefficient of variation is 6.52\% and the energy-weighted phase
standard deviation is 5.04$^\circ$, whereas the median tachometer phase-reference standard
error is only 0.186$^\circ$. About 69\% of the phase-variation spectral power lies below
0.05 Hz. Consequently, increasing a short ODS record from 0.5 to 5 s improves the median
MAC relative to the 80-s mean field only from 0.9874 to 0.9910, while the magnitude-vector
error decreases from 7.23\% to 5.50\% and the weighted phase mismatch from 5.18$^\circ$ to
4.55$^\circ$. HODMD, ESPRIT, interpolated Fourier estimation, sinusoidal least squares and
direct synchronous extraction all approach the same ceiling. The dominant limitation is
therefore slow operational variability relative to the motor reference rather than
tachometer quantization or spectral-estimator choice. This establishes a practical minimum
record-length criterion for sequential phase-referenced ODS measurements and an
experimentally measurable repeatability budget.
\end{abstract}


\end{frontmatter}

\section{Introduction}

Operating deflection shapes characterize the complex vibration field of a structure under
its actual operating forces. When many simultaneous channels are unavailable, industrial
ODS campaigns commonly use a roving sensor together with a fixed response or rotational
phase reference. Order-referenced ODS processing under rotating excitation is therefore
well established \cite{Vold2000,Batel2003}, as are computed-order-tracking methods that
reconstruct angular position from uniformly sampled vibration and keyphasor data
\cite{FyfeMunck1997,Bossley1999}.

The central practical assumption in a sequential campaign is less often quantified: after
phase registration, the operating response must remain sufficiently repeatable while the
sensor is moved between points. If the complex response itself drifts slowly relative to
the shaft reference, no local spectral estimator can reconstruct a unique instantaneous
global field from measurements acquired minutes apart. Increasing the duration of each local
record reduces random spectral uncertainty, but cannot average away a change in the
underlying operational phasor without changing the physical quantity being estimated.

This distinction is important in the present dataset because several local estimators give
nearly the same short-window ODS. Higher-order dynamic mode decomposition (HODMD)
\cite{LeClaincheVega2017}, ESPRIT \cite{RoyKailath1989}, interpolated Fourier analysis
and an order-informed sinusoidal least-squares fit all provide similar complex coefficients
once referred to the same motor phase. HODMD remains useful as a delay-coordinate spectral
estimator and has a documented history in experimental structural dynamics
\cite{Mendez2019,Mendez2021,MendezFernandez2025}, but the present problem does not require
an estimator-superiority claim.

The objective of this work is therefore metrological rather than algorithmic: to construct
an error budget for sequential phase-referenced ODS measurements and determine what limits
their accuracy as the local record length is shortened. The analysis separates (i) trigger
quantization and phase-reference uncertainty, (ii) short-window spectral-estimator
differences, and (iii) true block-to-block variability of the registered operational
phasor. A delay-order sensitivity study is retained to place HODMD in context, but the main
result concerns the repeatability floor of the industrial measurement itself.

\section{Experimental system and acquisition}

\begin{figure}[htbp]
\centering
\includegraphics[width=0.76\linewidth]{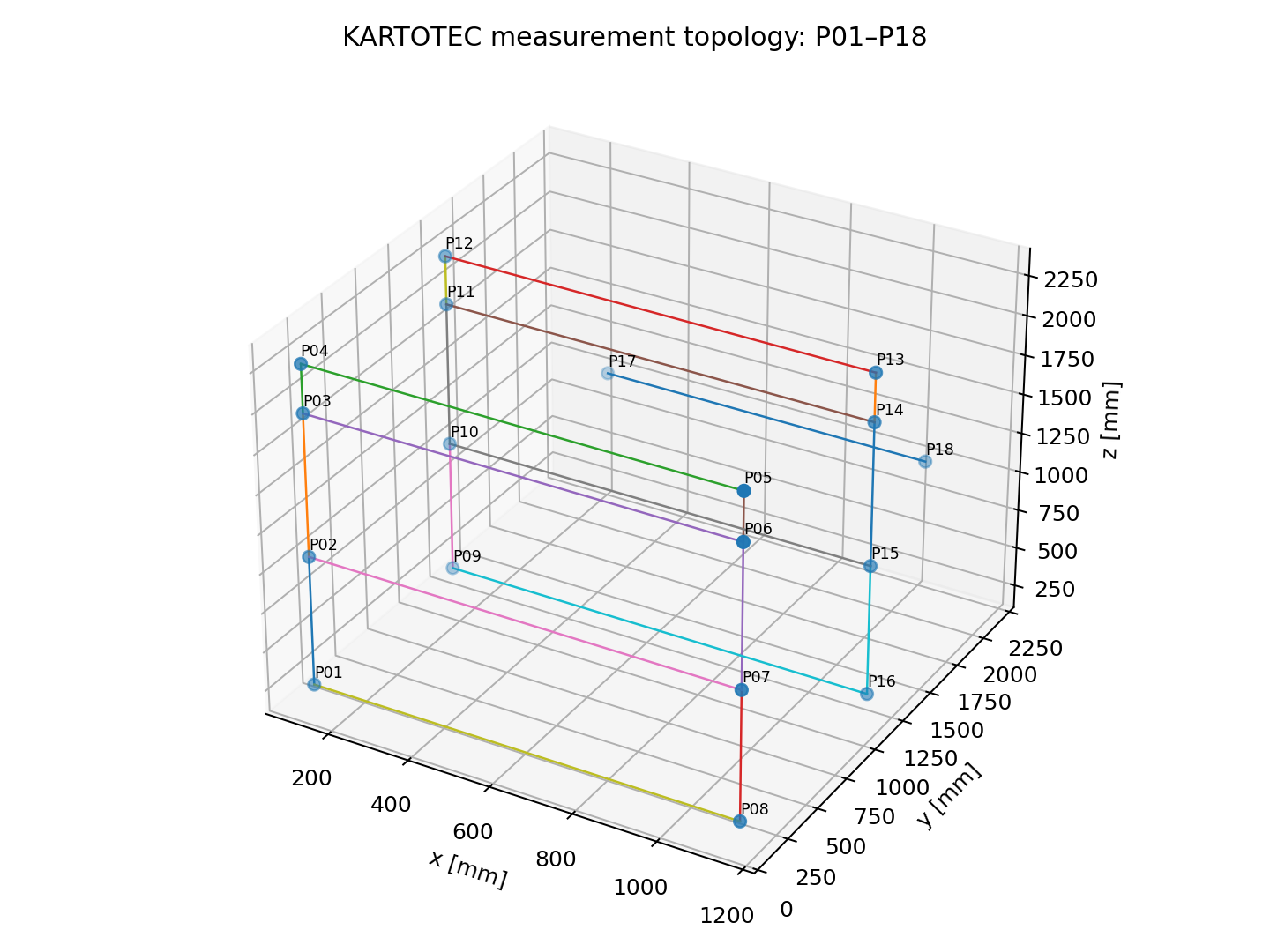}
\caption{Measurement topology. X and Y were acquired sequentially; connecting lines only
indicate the measured structural topology.}
\label{fig:topology}
\end{figure}

The measurements were acquired on the structural support of the tension/braking system of
an industrial paperboard rewinder operated by KARTOTEC. Eighteen points, P01--P18, were
measured in two horizontal directions as separate directional records, giving 36 sequential
waveforms. The geometry used for ODS reconstruction is shown in
Fig.~\ref{fig:topology}.

A PR\"UFTECHNIK VIBXPERT II/OMNITREND system stored vibration velocity and a
once-per-revolution motor trigger. Each waveform contains 327\,680 samples at 4096 Hz,
corresponding to 80 s. The setup metadata indicate a 2-Hz high-pass and a 1000-Hz
low-pass filter. The 36 records do not overlap in time, and X and Y at the same point are
also sequential. Any reconstructed X--Y orbit is therefore a phase-registered orbit under a
repeatability assumption rather than a simultaneous orbit measurement.

The dominant operating component is motor 1X at approximately 13.583 Hz. The nominal belt
ratio places secondary-shaft 2X in the same band, but exact equality cannot be guaranteed
because of belt slip. The paper therefore identifies the component as motor 1X.

\section{Methods}

\subsection{All-pulse tachometer regression}

The trigger is stored at integer sample indices. Near 815 rpm, consecutive pulses are
separated by either 301 or 302 samples. Converting each interval directly to RPM therefore
creates a two-level sequence that reflects sampling quantization.

For each analysis window, all pulse times are fitted by
\begin{equation}
t_p=\tau+pP+\epsilon_p,\qquad p=0,\ldots,n_p-1,
\end{equation}
using ordinary least squares. The estimated period $P$ defines the local motor frequency
$f_{1X}=1/P$, while $\tau$ defines the reference phase origin. This is consistent with the
computed-order-tracking principle that angular resampling accuracy depends critically on
keyphasor timing \cite{FyfeMunck1997,Bossley1999}.

\subsection{Registered synchronous phasor}

For a local vibration window $v_i[n]$, the registered motor-1X coefficient is
\begin{equation}
V_i=\frac{2}{N}\sum_{n=0}^{N-1}
\left(v_i[n]-\overline v_i\right)
\exp\!\left[-2\pi\mathrm{i}\frac{t_n-\widehat\tau}{\widehat P}\right].
\end{equation}
The same expression over the complete 80-s record defines a time-averaged reference field.
It is not interpreted as an instantaneous truth; rather, it provides the long-record mean
phasor against which short-window fields are compared.

Shape agreement is quantified by
\begin{equation}
\mathrm{MAC}(\mathbf a,\mathbf b)=
\frac{|\mathbf a^H\mathbf b|^2}
{(\mathbf a^H\mathbf a)(\mathbf b^H\mathbf b)}.
\end{equation}
Physical magnitude error is reported without an optimal global rescaling:
\begin{equation}
\epsilon_{|V|}=
\frac{\||\mathbf a|-|\mathbf b|\|_2}{\||\mathbf b|\|_2}.
\end{equation}
A reference-energy-weighted phase RMS is also computed,
\begin{equation}
\sigma_\phi=
\sqrt{\frac{\sum_i |V_i^{80}|^2\Delta\phi_i^2}
{\sum_i |V_i^{80}|^2}}.
\end{equation}

\subsection{Operational-variability experiment}

Each 80-s record is divided into eighty non-overlapping 1-s blocks. For every block and
channel, the motor-1X coefficient is registered by the all-pulse fit above. The amplitude
coefficient of variation and the circular phase standard deviation are then evaluated over
the 80 blocks. The phase and relative-amplitude sequences are sampled at 1 Hz and analyzed
with Welch spectra to determine whether the variability is white or concentrated at slow
time scales.

\subsection{Short-window error budget}

Short ODS fields are reconstructed for $T=0.5$, 1, 2 and 5 s at 50 deterministic offsets
spanning the records. These overlapping offsets are used to describe sensitivity to window
placement; they are not statistically independent confidence samples. In particular, only
16 disjoint 5-s windows exist in an 80-s record.

The contribution of the trigger is represented by the standard error of the all-pulse phase
origin. The contribution of operational variability is represented by the short synchronous
field relative to the 80-s mean field. If the error were dominated by uncorrelated
measurement noise, increasing the record length from 0.5 to 5 s would reduce the
standard-error scale by approximately $\sqrt{10}\simeq3.16$.

\subsection{Spectral estimators as comparators}

HODMD, ESPRIT, interpolated FFT and order-informed sinusoidal least squares are retained as
comparators. HODMD and ESPRIT operate on a 256-Hz polyphase-resampled signal. For HODMD, a
time-delay state is constructed and the complex frequency is obtained from a direct SVD of
the Hankel matrix; the physical stationary phasor is then re-estimated by least squares over
the complete local window. ESPRIT is followed by the same phasor fit. Consequently, these
two algorithms contribute primarily the frequency estimate in the present forced-response
comparison.

Because delay dimension is not universal, HODMD is additionally swept from small embeddings
to $d/N=0.5$ at every record length. This sensitivity study uses 12 well-spaced offsets per
duration and is descriptive rather than inferential.

\section{Results}

\subsection{The trigger is quantization limited}

\begin{figure}[htbp]
\centering
\includegraphics[width=0.84\linewidth]{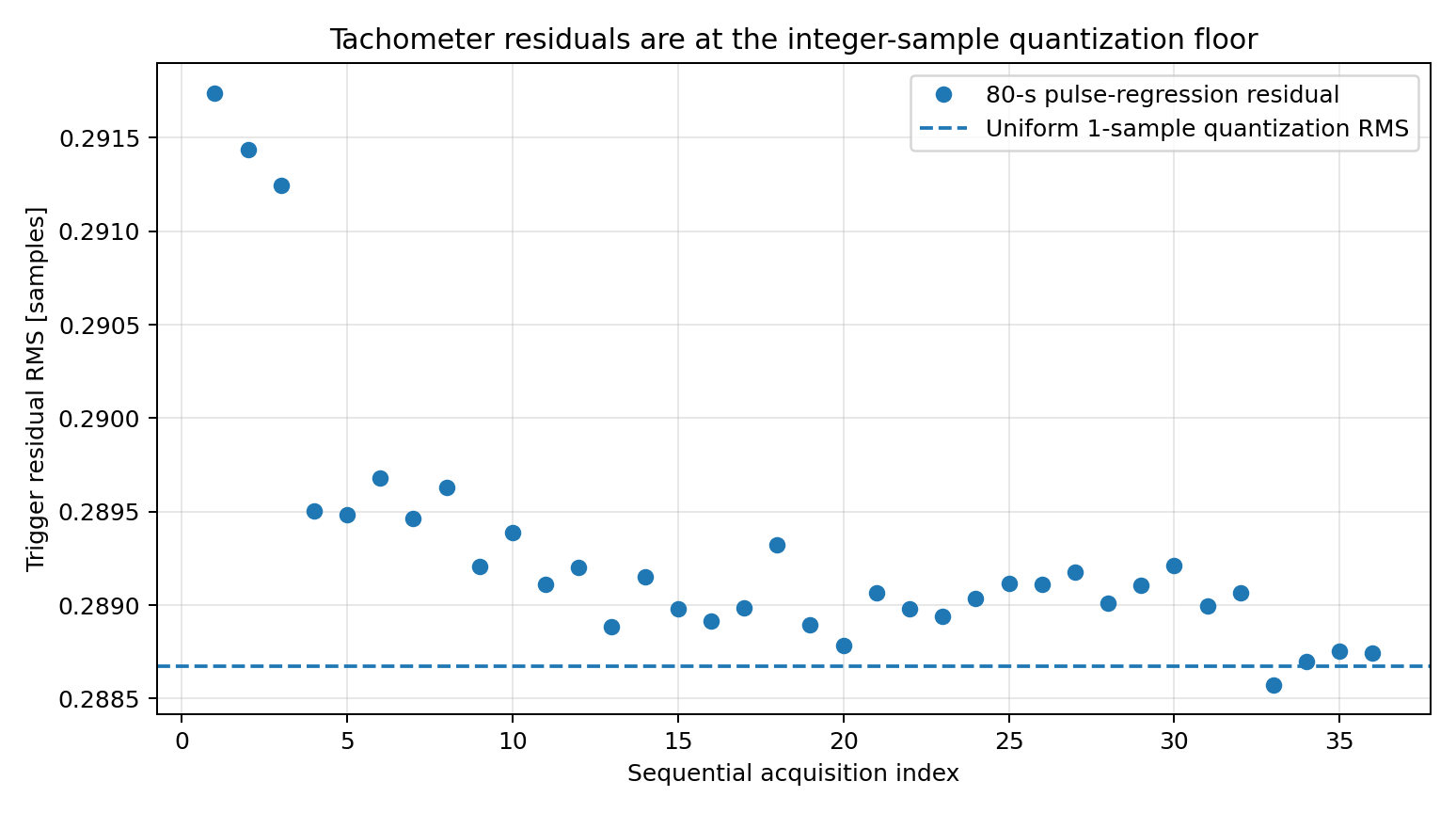}
\caption{Residual of the 80-s all-pulse tachometer fit. The residual level coincides with
the integer-sample quantization floor.}
\label{fig:quant}
\end{figure}

The full-record pulse-regression residual has a mean RMS value of
0.2893 samples, essentially identical to the RMS of uniform one-sample quantization,
$1/\sqrt{12}=0.2887$ samples. Figure~\ref{fig:quant} shows the result across all
36 acquisitions.

The fitted 80-s speed has a campaign mean of 814.9545 rpm. The between-record standard
deviation is $5.5\times10^{-4}$ rpm, while the median single-record standard error from
the regression is $7.6\times10^{-5}$ rpm. More importantly, the within-record residual is
already at the timing-quantization floor, so any true speed modulation below that level is
not identifiable from this trigger.

\begin{figure}[htbp]
\centering
\includegraphics[width=0.84\linewidth]{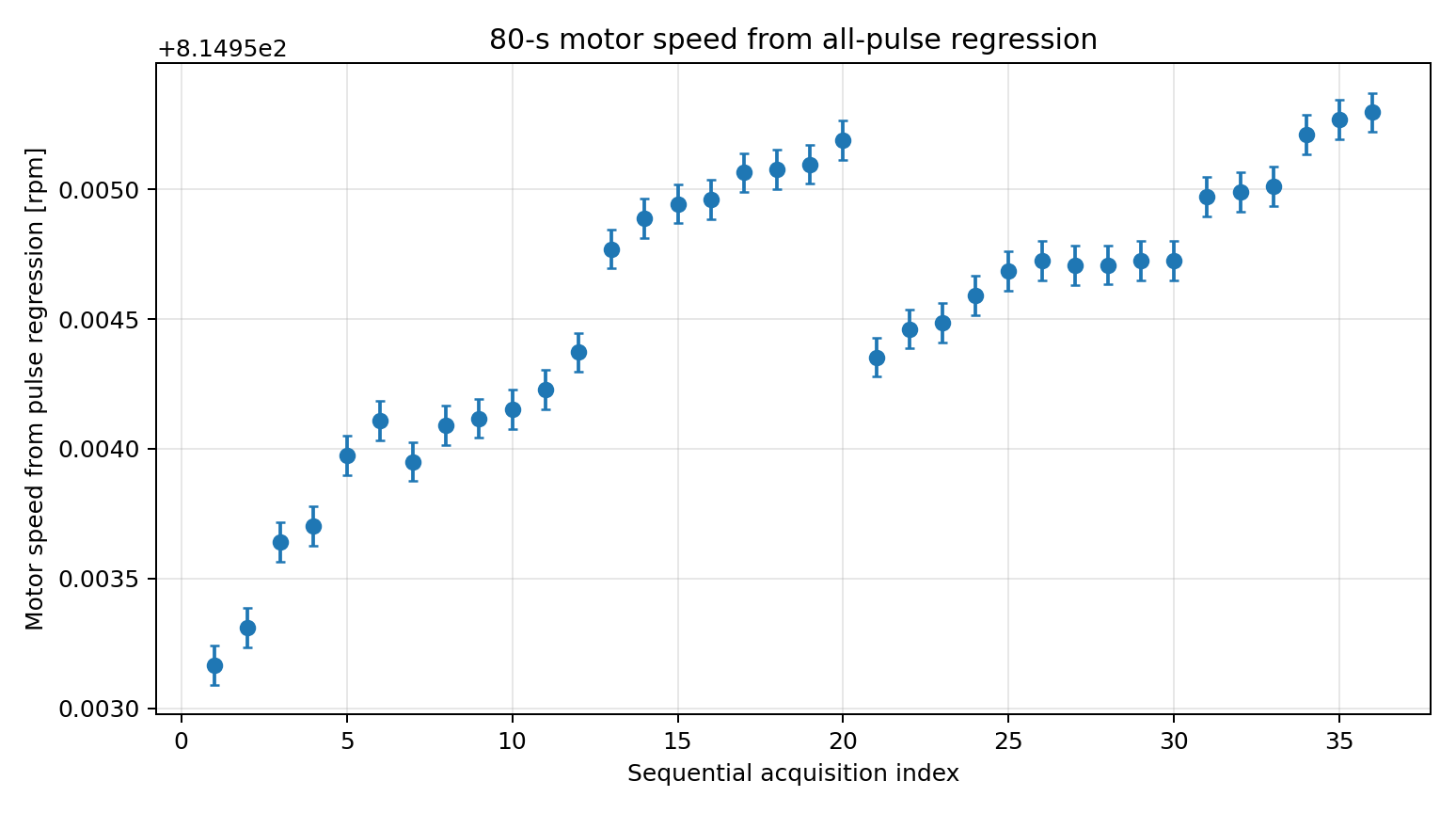}
\caption{Motor speed obtained from the all-pulse 80-s regression. Error bars are regression
standard errors, not single-pulse RPM scatter.}
\label{fig:rpmreg}
\end{figure}

\subsection{The registered operational phasor is not perfectly repeatable}

The 1-s block analysis reveals substantially larger response variability than the
tachometer uncertainty. Across channels, the median amplitude coefficient of variation is
4.30\%, and the reference-energy-weighted value is 6.52\%. The median circular phase
standard deviation is 3.67$^\circ$, while the energy-weighted phase standard deviation is
5.04$^\circ$. The corresponding median tachometer phase-reference standard error at 1 s is
only 0.186$^\circ$.

\begin{figure}[htbp]
\centering
\includegraphics[width=0.88\linewidth]{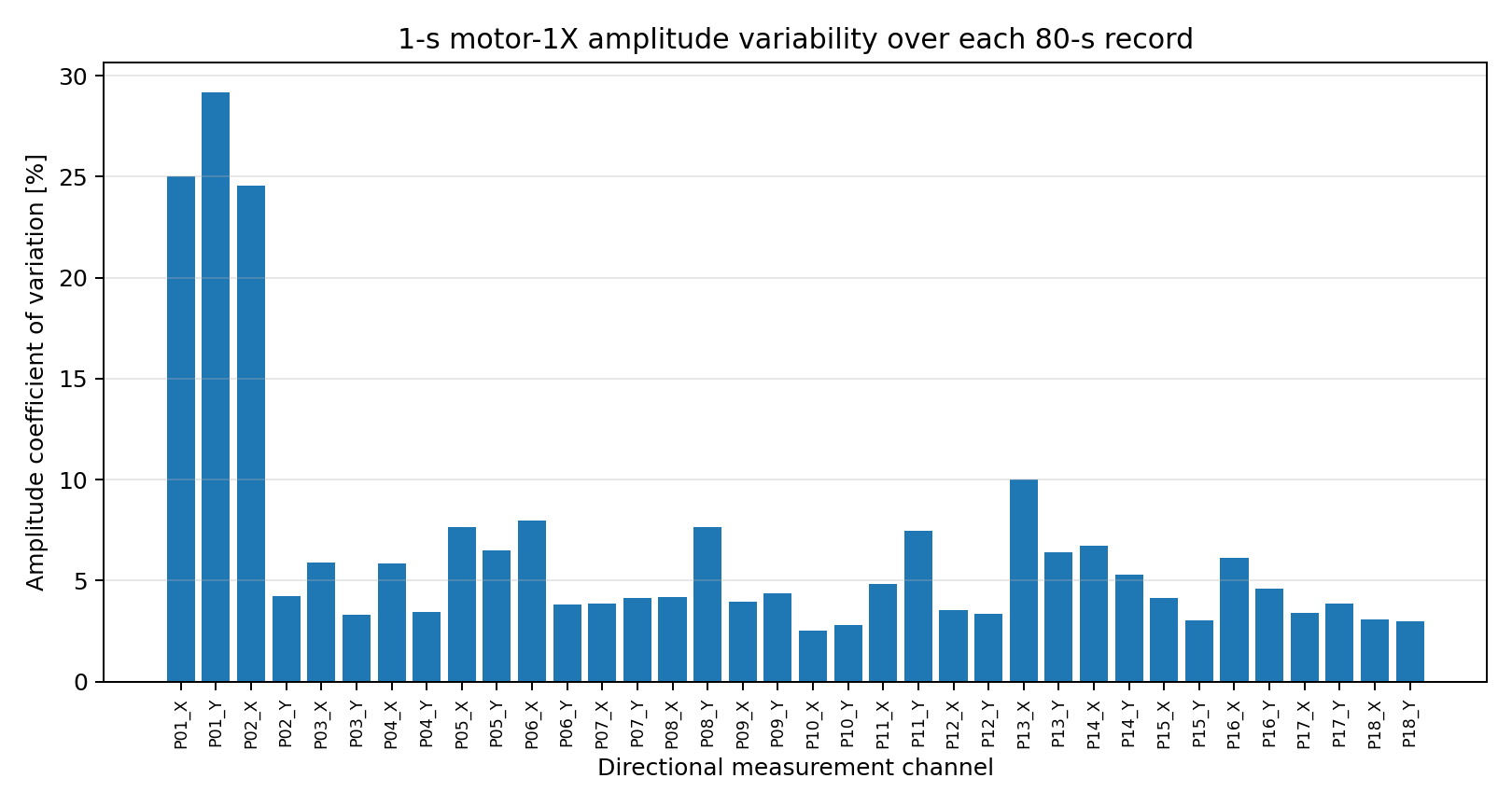}
\caption{Amplitude variability of the registered motor-1X phasor in eighty non-overlapping
1-s blocks per record.}
\end{figure}

\begin{figure}[htbp]
\centering
\includegraphics[width=0.88\linewidth]{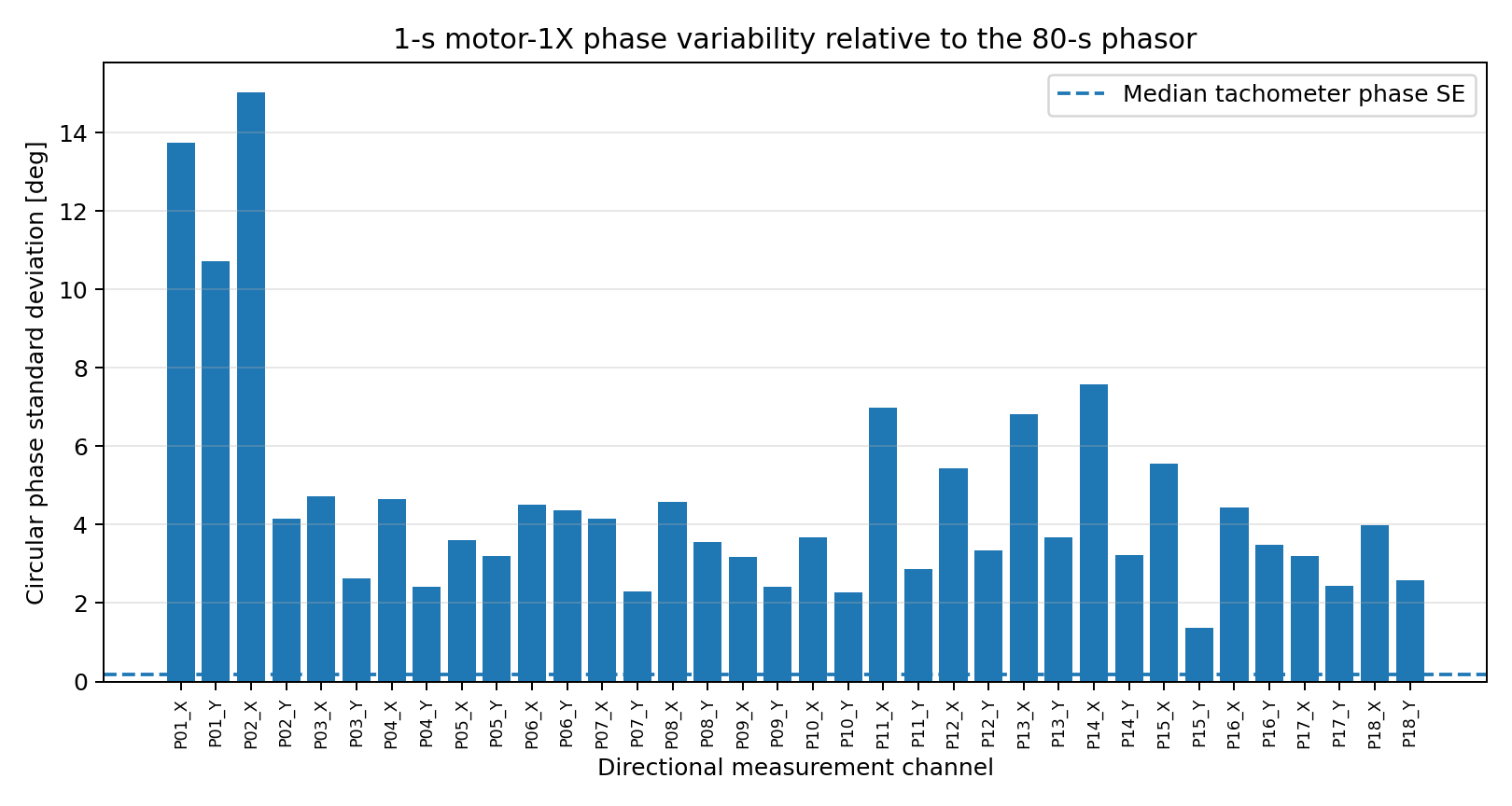}
\caption{Circular phase variability of the registered motor-1X phasor. The dashed line is
the median tachometer phase-reference standard error.}
\end{figure}

The phase variability is slow rather than white. Approximately 69\% of the
energy-weighted phase-fluctuation power lies below 0.05 Hz and 81\% below 0.10 Hz.
Amplitude fluctuations are also low-frequency dominated, with approximately 46\% of their
power below 0.05 Hz and 67\% below 0.10 Hz.

\begin{figure}[htbp]
\centering
\includegraphics[width=0.84\linewidth]{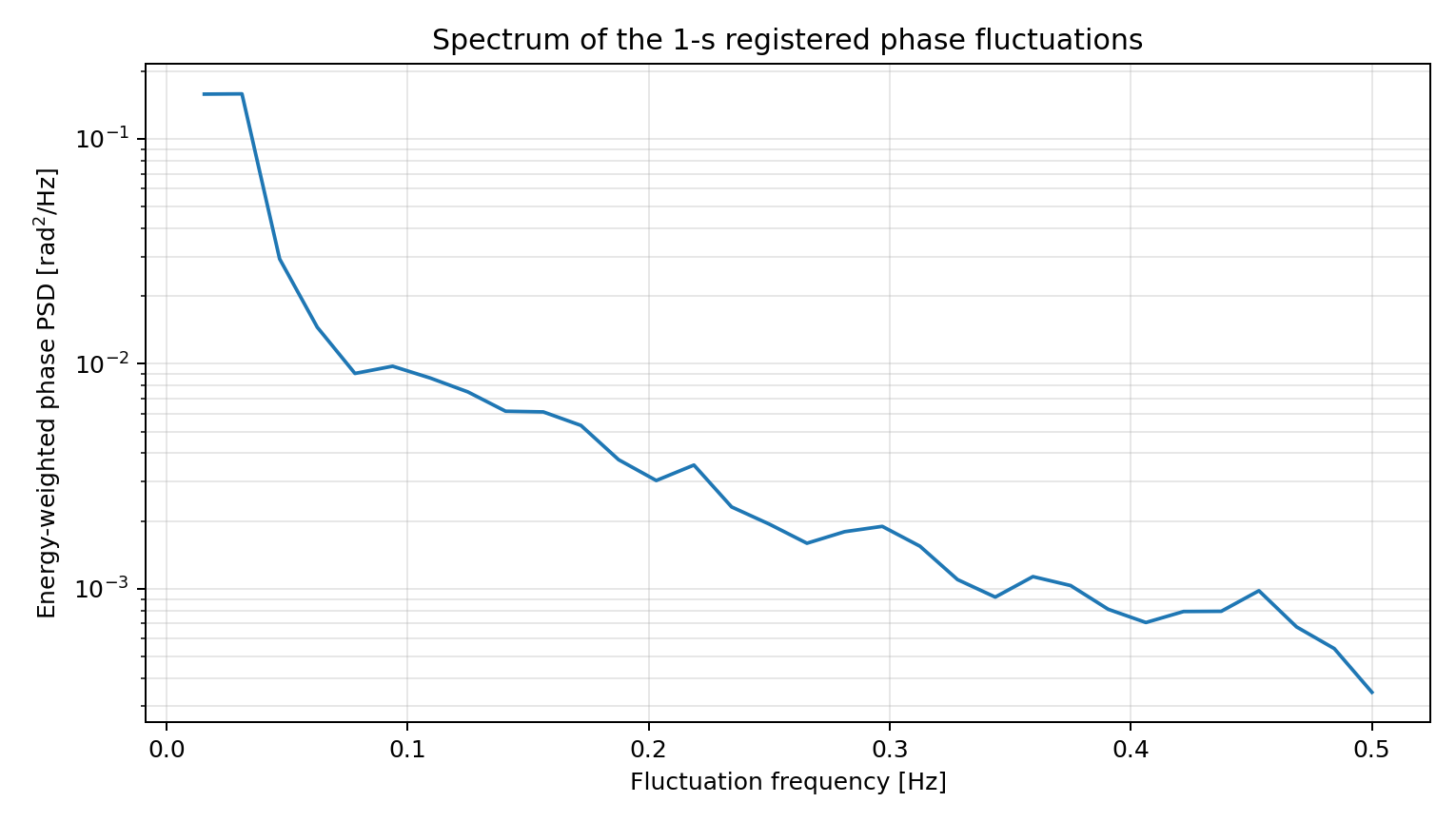}
\caption{Energy-weighted spectrum of the 1-s registered phase fluctuations. Because the
record is only 80 s long, the low-frequency content is interpreted as slow variability
rather than assigned to a unique physical mechanism.}
\label{fig:phasepsd}
\end{figure}

The data alone do not distinguish whether this slow modulation originates from process
loads, belt-transmission effects, structural nonstationarity, or a combination of them.
They do show that the dominant repeatability limit is in the response field, not in the
motor-reference timing.

\subsection{A short-record accuracy floor}

Table~\ref{tab:budget} gives the direct synchronous short-window field relative to the
80-s mean field.

\begin{table}[htbp]
\centering
\caption{Error budget of the short phase-referenced ODS.}
\label{tab:budget}
\small
\begin{tabular}{rrrrr}
\toprule
$T$ [s] & MAC & $100\epsilon_{|V|}$ [\%] & $\sigma_\phi$ [deg] &
tach phase SE [deg] \\
\midrule
0.5 & 0.9874 & 7.23 & 5.18 & 0.260 \\
1 & 0.9888 & 6.51 & 4.82 & 0.186 \\
2 & 0.9897 & 6.06 & 4.69 & 0.134 \\
5 & 0.9910 & 5.50 & 4.55 & 0.084 \\
\bottomrule
\end{tabular}
\end{table}

Increasing $T$ by a factor of ten improves the magnitude-vector error only from 7.23\% to
5.50\% (a factor of 1.31) and the weighted phase mismatch only from
5.18$^\circ$ to 4.55$^\circ$ (a factor of 1.14). These reductions are far smaller than the
factor $\sqrt{10}\simeq3.16$ expected if uncorrelated noise were the dominant source.
The tachometer contribution simultaneously decreases from only 0.260$^\circ$ to
0.084$^\circ$.

\begin{figure}[htbp]
\centering
\includegraphics[width=0.84\linewidth]{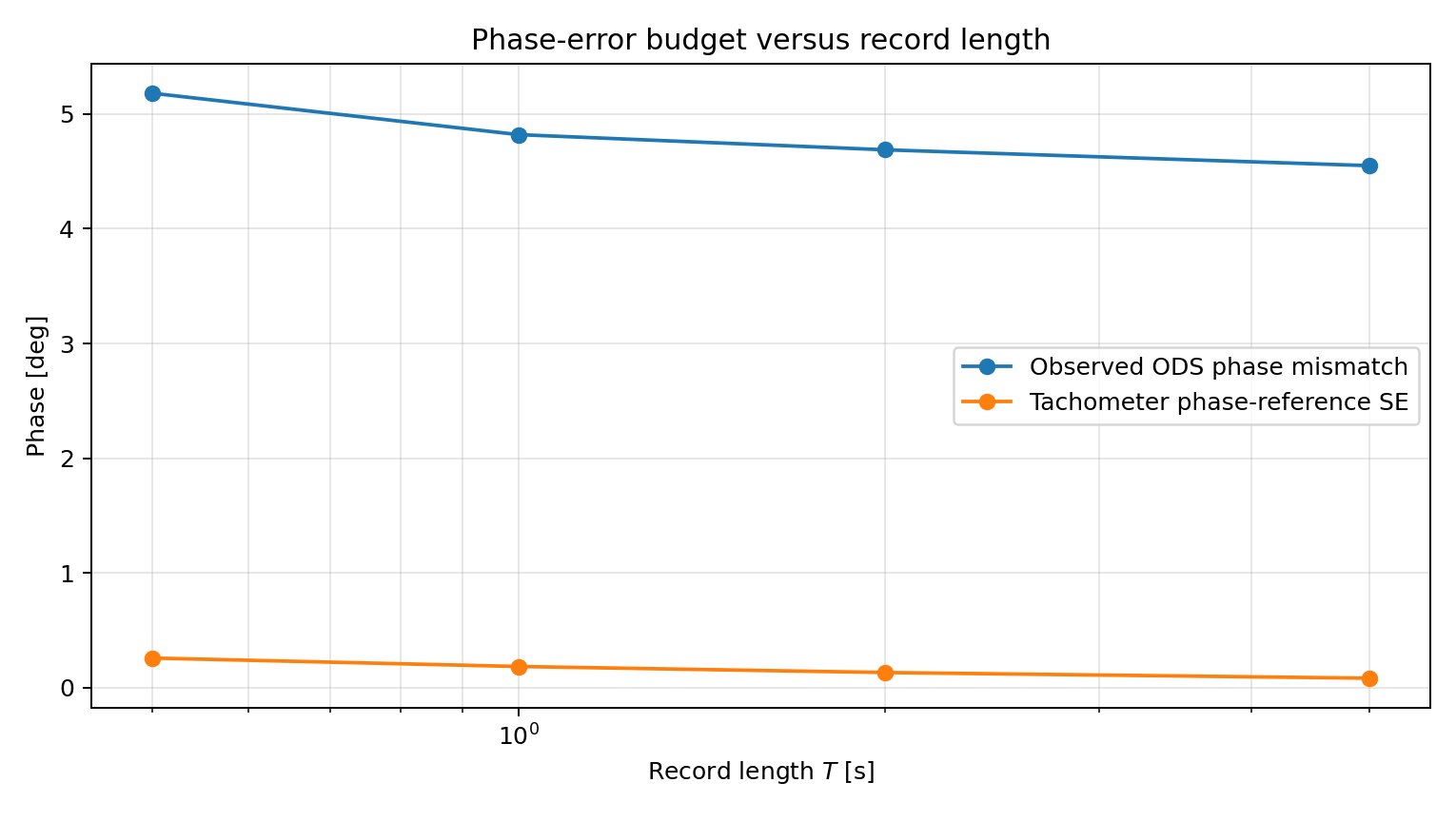}
\caption{Observed phase mismatch of the short ODS compared with the tachometer
phase-reference standard error.}
\label{fig:budget}
\end{figure}

The 1-s block variability and the short-window error budget are mutually consistent:
the response itself fluctuates by about 6.5\% in amplitude and 5$^\circ$ in phase, which is
of the same order as the residual short-window mismatch to the 80-s mean field.

\subsection{Spectral estimators reach the same ceiling}

Table~\ref{tab:estimators} compares the five local extraction methods. HODMD and ESPRIT
are followed by the same stationary phasor refit, so in this forced-response experiment
they act mainly as frequency detectors.

\begin{table*}[htbp]
\centering
\caption{Comparator methods relative to the 80-s mean ODS. HODMD and ESPRIT use
$d=30$ in this table; their delay sensitivity is examined separately.}
\label{tab:estimators}
\small
\begin{tabular}{rrrrr}
\toprule
$T$ [s] & Method & Coverage [\%] & MAC & $100\epsilon_{|V|}$ [\%] \\
\midrule
0.5 & Sync. & 100.0 & 0.9874 & 7.23 \\
0.5 & FFT & 100.0 & 0.9864 & 6.73 \\
0.5 & ESPRIT & 100.0 & 0.9864 & 6.74 \\
0.5 & LS & 100.0 & 0.9872 & 6.73 \\
0.5 & HODMD & 100.0 & 0.9868 & 6.74 \\
1 & Sync. & 100.0 & 0.9888 & 6.51 \\
1 & FFT & 100.0 & 0.9862 & 6.50 \\
1 & ESPRIT & 97.2 & 0.9865 & 6.52 \\
1 & LS & 100.0 & 0.9877 & 6.51 \\
1 & HODMD & 97.2 & 0.9873 & 6.56 \\
2 & Sync. & 100.0 & 0.9897 & 6.06 \\
2 & FFT & 100.0 & 0.9870 & 6.05 \\
2 & ESPRIT & 94.4 & 0.9870 & 6.27 \\
2 & LS & 100.0 & 0.9892 & 6.07 \\
2 & HODMD & 94.4 & 0.9875 & 6.22 \\
5 & Sync. & 100.0 & 0.9910 & 5.50 \\
5 & FFT & 100.0 & 0.9867 & 5.53 \\
5 & ESPRIT & 91.7 & 0.9805 & 6.25 \\
5 & LS & 100.0 & 0.9891 & 5.62 \\
5 & HODMD & 91.7 & 0.9843 & 6.23 \\
\bottomrule
\end{tabular}
\end{table*}

At 0.5 s, all methods give MAC between 0.9864 and 0.9874 and magnitude errors between
6.73\% and 7.23\%. The spread among algorithms is much smaller than the common mismatch to
the 80-s mean field. The same pattern persists at 1 and 2 s. This convergence is the
empirical basis for attributing the accuracy floor to operational variability rather than
to the local estimator.

\subsection{The 5-s HODMD drop is a delay-dimension effect}

The apparent loss of HODMD/ESPRIT coverage at 5 s with fixed $d=30$ is not caused by speed
drift. Extending the delay sweep to $d/N=0.5$ at every duration shows that the fixed delay
becomes too small relative to the record length.

\begin{table}[htbp]
\centering
\caption{Fixed versus proportional HODMD delay. The proportional column is the tested
$d/N$ value closest to 0.2.}
\small
\begin{tabular}{rrrrrrrrr}
\toprule
$T$ & $d$ & $d/N$ & cov. [\%] & MAC & $d_{0.2N}$ & $d/N$ & cov. [\%] & MAC \\
\midrule
0.5 & 30 & 0.234 & 100.0 & 0.9864 & 26 & 0.203 & 98.6 & 0.9856 \\
1 & 30 & 0.117 & 97.2 & 0.9873 & 51 & 0.199 & 100.0 & 0.9871 \\
2 & 30 & 0.059 & 94.4 & 0.9874 & 102 & 0.199 & 100.0 & 0.9882 \\
5 & 30 & 0.023 & 91.7 & 0.9843 & 256 & 0.200 & 100.0 & 0.9898 \\
\bottomrule
\end{tabular}
\end{table}

At 5 s, increasing the delay from $d=30$ ($d/N=0.023$) to $d=256$
($d/N=0.20$) restores median coverage from 91.7\% to 100\% and raises the full-field MAC
from 0.9843 to 0.9898.

\begin{figure}[htbp]
\centering
\includegraphics[width=0.84\linewidth]{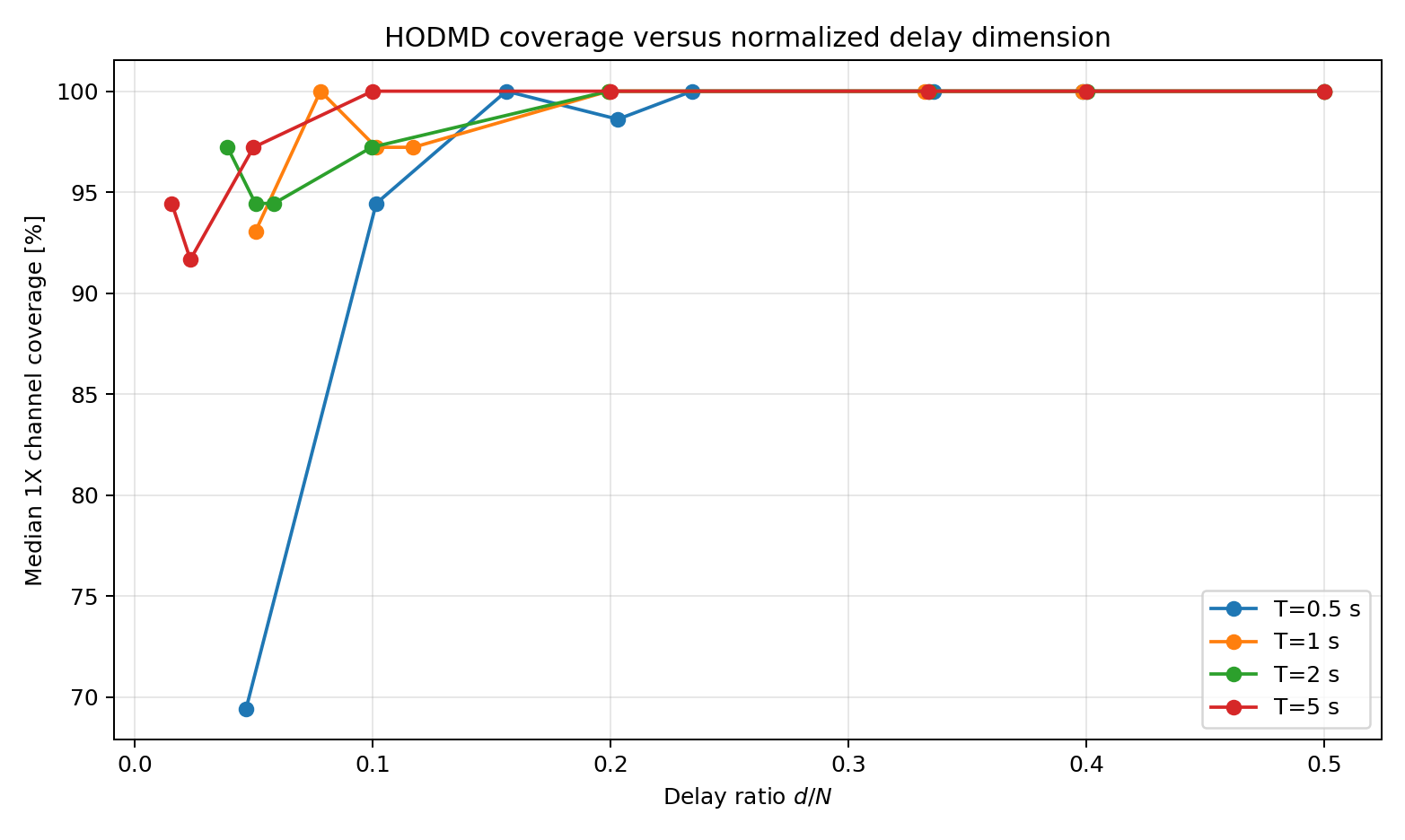}
\caption{HODMD channel coverage as a function of normalized delay dimension.}
\label{fig:dsweepcov}
\end{figure}

\begin{figure}[htbp]
\centering
\includegraphics[width=0.84\linewidth]{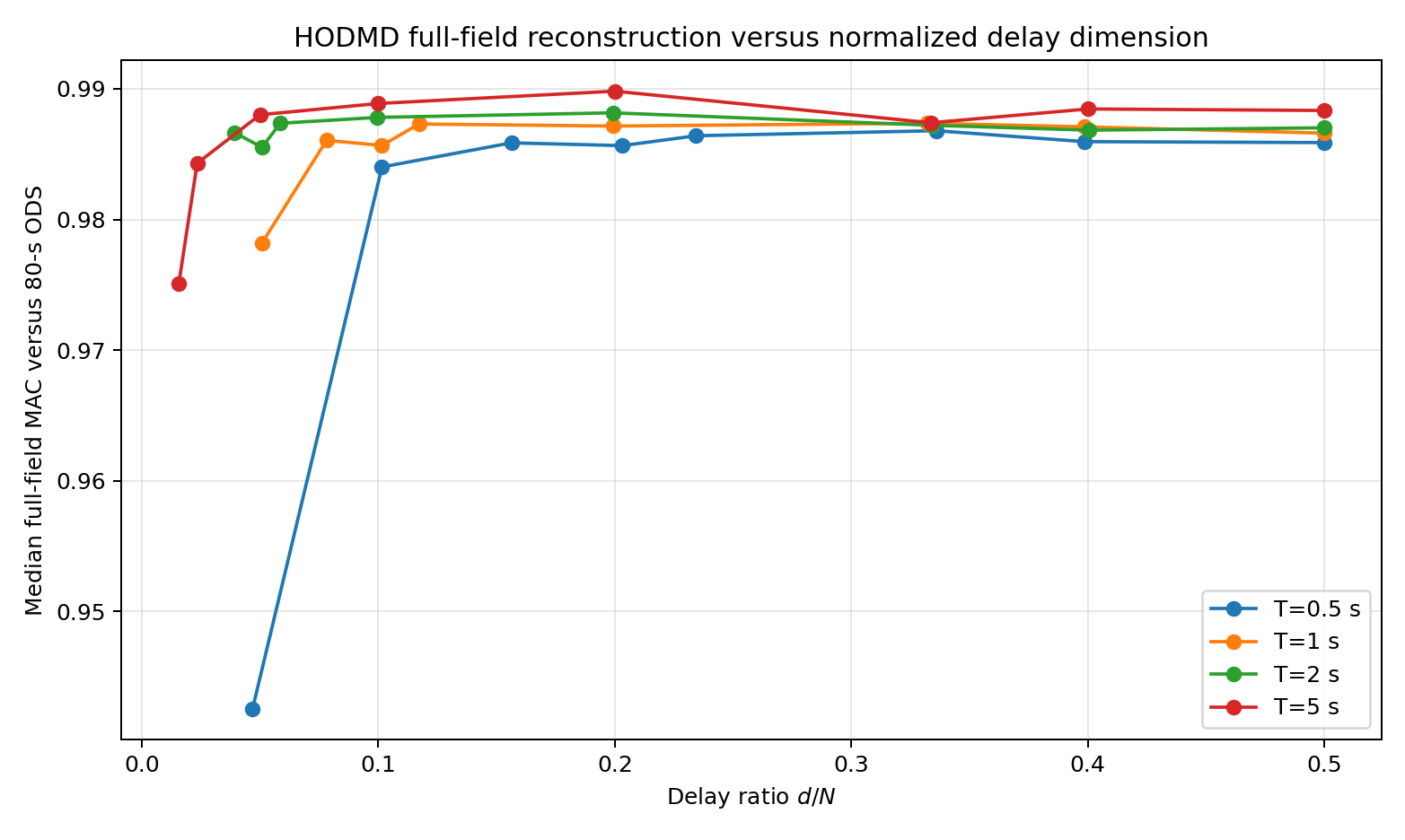}
\caption{HODMD full-field MAC as a function of normalized delay dimension.}
\label{fig:dsweepmac}
\end{figure}

Thus the fixed-delay decline does not alter the main error-budget result: after a
sufficient delay dimension is used, HODMD approaches the same operational-variability
ceiling as the conventional estimators.

\subsection{Negative control without phase registration}

Without inter-setup phase registration, the observed median MAC at 1 s is approximately
0.008--0.009 for all four spectral estimators. The iid uniform-phase approximation using
the measured amplitudes gives an expected mean of about 0.0575 and an exponential median
near 0.040. The observed distribution is lower, showing that the actual acquisition phases
are not iid uniform; they are a deterministic consequence of the sequential acquisition
schedule. The negative control is therefore useful only to demonstrate loss of coherent
spatial phase, not as a calibrated random-phase null model.

\begin{figure}[htbp]
\centering
\includegraphics[width=0.80\linewidth]{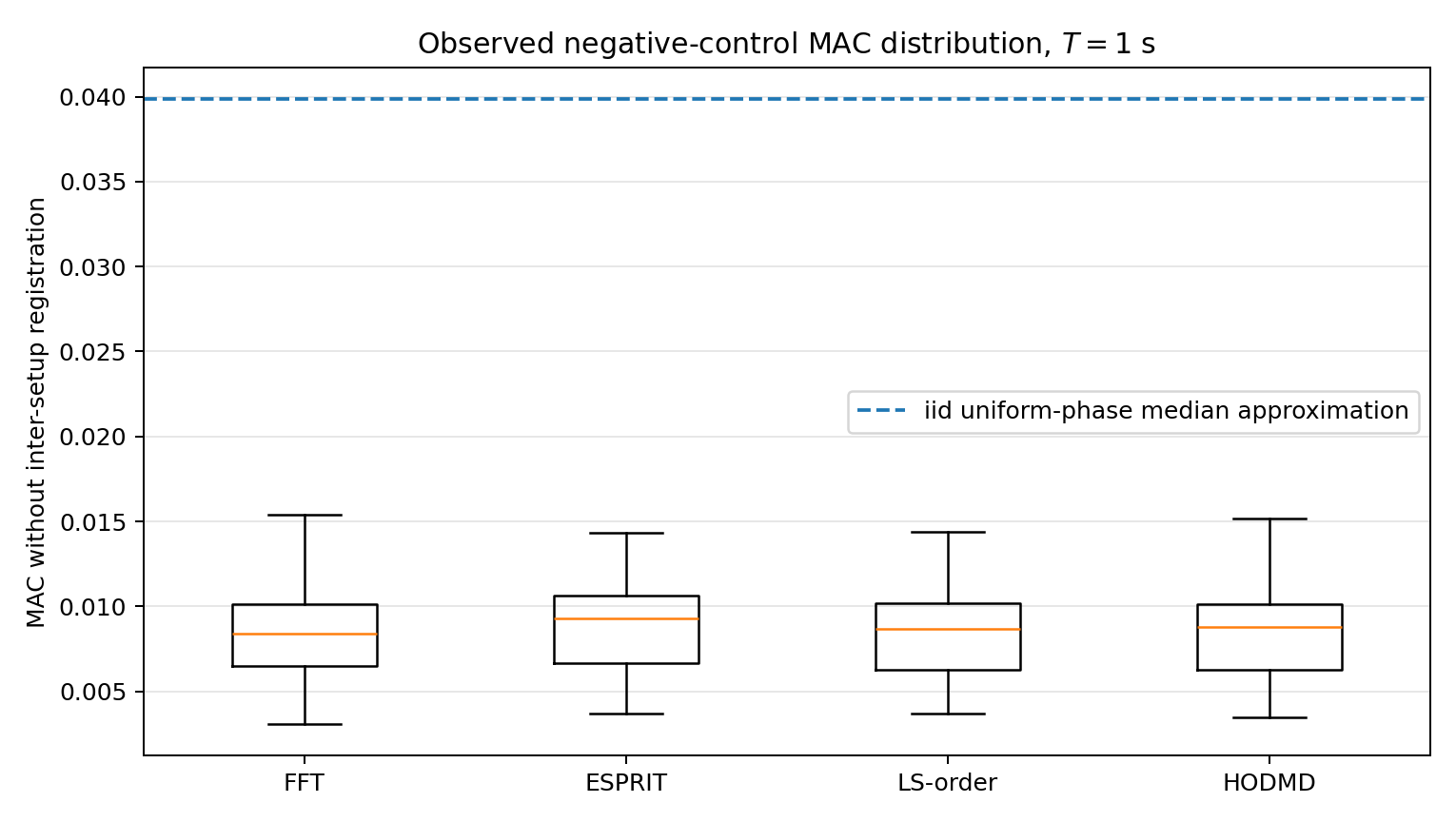}
\caption{Observed no-registration MAC at 1 s. The dashed line is the iid uniform-phase
median approximation, which is not supported by the deterministic acquisition-phase
pattern.}
\end{figure}

\section{Discussion}

The experiment changes the practical interpretation of short-record roving ODS
measurements. The tachometer is sufficiently precise once all pulses are used: its 1-s
phase-reference uncertainty is roughly twenty-five times smaller than the measured
energy-weighted phase variability of the operational response. Likewise, changing the
spectral estimator changes the reconstructed field much less than the field changes from
one local operating interval to another.

The resulting accuracy floor is therefore a repeatability budget. The 80-s ODS is best
viewed as a mean operational field, while a 0.5--5-s local measurement is a realization
drawn from a slowly varying process. Longer records reduce random estimation uncertainty,
but they do not force the local realization to coincide with the long-time mean. This
explains why ten times more data produce only a modest improvement.

This result also defines when a fixed reference accelerometer would be valuable. A
tachometer registers components phase-locked to the motor; it cannot provide a unique
inter-setup phase for arbitrary non-order-related components. A simultaneous structural
reference would both track slow field changes and provide phase for stationary components
whose frequencies are not prescribed by shaft order. Such a campaign would be the more
appropriate setting for testing blind multicomponent estimators such as HODMD as a primary
identification tool.

The low-frequency phase spectrum does not identify the physical cause of the drift. Belt
slip, process-load fluctuations and slowly changing structural forcing remain plausible,
but the present 80-s record does not separate them. The contribution of this paper is
therefore the measurement budget itself, not a causal diagnosis of the modulation.

The 50 window offsets are intentionally overlapping and should not be interpreted as
independent statistical replicates. They describe sensitivity to local window placement.
For 5-s windows, at most 16 disjoint segments are available in an 80-s record.

\section{Conclusions}

The dominant uncertainty in this sequential industrial ODS campaign is not the motor
tachometer and not the choice among standard local spectral estimators. It is the slow
variation of the registered operational response itself.

The key quantitative findings are:
\begin{itemize}
\item the full-record tachometer regression residual is 0.289 samples RMS, equal to the
integer-sample quantization floor;
\item 1-s registered motor-1X blocks exhibit an energy-weighted amplitude CV of 6.52\% and
an energy-weighted phase standard deviation of 5.04$^\circ$;
\item the corresponding tachometer phase-reference standard error is only
0.186$^\circ$;
\item approximately 69\% of the phase-fluctuation power lies below 0.05 Hz;
\item increasing local record length from 0.5 to 5 s changes MAC only from 0.9874 to
0.9910 and magnitude error from 7.23\% to 5.50\%;
\item HODMD, ESPRIT, FFT, sinusoidal least squares and direct synchronous extraction all
approach this same ceiling once their parameters are adequate.
\end{itemize}

For the present machine, records of order 0.5--1 s already reach the practical
repeatability floor of the phase-referenced ODS. Longer records are still useful for weak
orders and spectral resolution, but they provide little improvement in the dominant 1X
field unless the underlying operational variability is also modeled or measured with a
simultaneous structural reference.

\section*{Acknowledgements}

The author gratefully acknowledges KARTOTEC for access to the industrial facility,
technical information on the machine and transmission system, support of the vibration
measurement campaign, and authorization to publish the experimental results.

\section*{CRediT authorship contribution statement}

Carlos Domingo Mendez Gaona: Conceptualization, Methodology, Software, Validation, Formal
analysis, Investigation, Data curation, Visualization, Writing -- original draft,
Writing -- review and editing, Project administration.

\section*{Funding}

This research received no specific grant from funding agencies in the public, commercial,
or not-for-profit sectors. The industrial measurement campaign originated in the context
of an engineering consultancy for KARTOTEC.

\section*{Data availability}

The raw vibration database contains industrial measurement records and plant-specific
metadata. Permission to publish experimental results does not by itself constitute
permission for unrestricted public release of the raw industrial dataset. Processed
benchmark tables and analysis scripts can be released subject to final authorization from
KARTOTEC.

\section*{Declaration of competing interest}

The measurement campaign originated in the context of an engineering consultancy for
KARTOTEC. This relationship is disclosed for transparency. KARTOTEC had no role in the
mathematical formulation of the uncertainty analysis or in the interpretation of the
reported metrics.

\end{document}